\documentclass[aip,jcp,reprint,amsmath,amssymb,citeautoscript,nofootinbib,numerical]{revtex4-2}

\usepackage{times}
\usepackage{mathptmx}
\DeclareMathAlphabet{\mathcal}{OMS}{cmsy}{m}{n}
\usepackage[T1]{fontenc}
\usepackage{mathrsfs}
\usepackage{amssymb}
\usepackage{bm}
\usepackage{xcolor}
\usepackage{graphicx}

\usepackage{hyperref}
\usepackage{cleveref}

\hypersetup{
    colorlinks=true,
    linkcolor=blue,
    urlcolor=blue,
    citecolor=blue,
}

\usepackage[version=4]{mhchem}
\usepackage{multirow}

\newcommand{\Pvv}{P^{\mathrm{vv}}}
\newcommand{\Tsym}{T_{\mathrm{sym}}}
\newcommand{\Doo}{D_{\mathrm{oo}}}
\newcommand{\Dvv}{D_{\mathrm{vv}}}
\newcommand{\nao}{n^{\mathrm{ao}}}
\newcommand{\kcalmolatom}{{\mathrm{kcal}\cdot\mathrm{mol}^{-1}\cdot\mathrm{atom}^{-1}}}
\newcommand{\Eccsd}{E^{\mathrm{CCSD}}_{\mathrm{corr}}}
\newcommand{\dEmp}{\Delta E^{\mathrm{MP2}}_{\mathrm{corr}}}

\definecolor{myred}{rgb}{0.8,0,0}

\begin{document}

    \title{Equivariant learning of mean-field, correlated, and transition density matrices}

    \author{Kecai Xuan}
    \affiliation{Department of Chemistry and Biochemistry, University of Maryland, College Park, Maryland, 20742, USA}
    \author{Zhuoran Long}
    \affiliation{Department of Chemistry and Biochemistry, University of Maryland, College Park, Maryland, 20742, USA}
    \author{Hong-Zhou Ye}
    \email{hzye@umd.edu}
    \affiliation{Department of Chemistry and Biochemistry, University of Maryland, College Park, Maryland, 20742, USA}
    \affiliation{Institute for Physical Science and Technology, University of Maryland, College Park, Maryland, 20742, USA}

    \begin{abstract}
        Predicting the electronic wavefunction is a central challenge in applying machine learning to quantum chemistry. Although the wavefunction contains much more information than any single observable, learning it is complicated by the way it transforms under molecular rotations. In this work, we extend the equivariant DeepH-E3 network from the one-particle Hamiltonian to three matrices in the atomic-orbital basis: the Hartree--Fock (HF) density matrix, the virtual--virtual block of the second-order M{\o}ller--Plesset (MP2) density matrix, and the transition density matrix of the lowest singlet excited state in configuration interaction singles (CIS).
        For the HF density matrix, McWeeny purification is built into the forward pass of the model for improved accuracy.
        A single model trained on molecules from the QM9 dataset predicts accurate HF energies, HOMO--LUMO gaps, and dipole moments for unseen and larger molecules, and, when used as the initial guess, saves self-consistent-field cycles compared to an atomic-density guess.
        In two exploratory applications, the MP2 density matrix learned from about 100 aspirin configurations selects frozen natural orbitals for coupled-cluster calculations whose correlation energies closely match those obtained with the exact MP2 density matrix, and the predicted transition density matrix, refined by a single Davidson iteration, yields CIS excitation energies with mean absolute errors of 0.1~eV or below for seven molecules. The remaining excited-state errors arise from nearly degenerate local excitations on distinct chromophore groups whose order changes with the molecular geometry, highlighting a key challenge for models that learn electronic structure from molecular geometry alone.
    \end{abstract}

    \maketitle

\section{Introduction}
\label{sec:intro}

The cost of electronic structure calculations limits both the size of the systems that can be studied and the level of theory that can be applied. Machine learning (ML) has emerged as a powerful surrogate that bypasses these calculations while retaining the accuracy needed for chemical applications. Examples include the prediction of electronic energies and forces\citep{batzner2022nequip, batatia2022mace} and of dipole moments and polarizabilities.\citep{grisafi2018sagpr, fedik2022beyond} More recently, advances in ML models have made it possible to learn the electronic wavefunction itself, which contains far more information than any single property.
One class of methods represents the many-electron wavefunction by a neural network that is optimized variationally, first for individual systems\citep{pfau2020ferminet, hermann2020paulinet} and more recently across molecules and geometries.\citep{scherbela2024transferable, foster2026orbformer}
Another class learns the wavefunction in a supervised manner from reference calculations, which is the approach taken here. In Hartree--Fock (HF) theory and Kohn--Sham density functional theory (DFT), the orbitals, and hence the single-determinant wavefunction, are given by the eigenvectors of the Fock or Kohn--Sham matrix, so supervised wavefunction learning has largely taken the form of learning this matrix in an atomic-orbital (AO) basis. Unlike scalar properties, these matrices transform according to the angular momenta of the atomic orbitals when the structure is rotated, a property known as equivariance. Both invariant and equivariant models have been developed to learn these matrices for molecules and solids: invariant models combine rotation-invariant features with bond directions, rotated training structures, or local coordinate frames,\citep{hegde2017mlham, schutt2019schnorb, li2022deeph} whereas equivariant models build the transformation rules into the network architecture.\citep{thomas2018tfn, geiger2022e3nn, unke2021phisnet, nigam2022equivariant, yu2023qhnet, yu2023qh9, zhang2022aceham, zhong2023transferable, gong2023deephe3, zhang2024selfconsistency, wang2024deqh, li2025wanet} The predicted matrices yield accurate orbital energies, electron densities, and band structures, and the models transfer to systems much larger than those used in training.\citep{unke2021phisnet, nigam2022equivariant, zhang2022aceham, li2022deeph, gong2023deephe3} In addition, the predictions can serve as initial guesses for self-consistent field (SCF) calculations, reducing the number of iterations required without loss of accuracy.\citep{schutt2019schnorb, unke2021phisnet, yu2023qh9, kim2025qhflow} Matrix learning has also been extended to Hamiltonians beyond semilocal DFT, such as those of hybrid functionals,\citep{tang2024deephhybrid} and to effective Hamiltonians trained to reproduce the properties of higher-level calculations.\citep{suman2025differentiable}

Another approach is to learn the one-particle reduced density matrix, which for a single determinant fully specifies the wavefunction and from which the energy, dipole moment, and atomic charges follow without diagonalization. It also contains more information than the electron density, which has been learned on real-space grids or in basis-set expansions.\citep{brockherde2017bypassing, grisafi2019density, jorgensen2022deepdft, grisafi2023salted, koker2024charge3net} A valid density matrix must, however, satisfy constraints that the Fock matrix does not. Its trace with the overlap matrix gives the number of electrons, and for a single determinant it must be idempotent, a nonlinear condition on the whole matrix that an elementwise loss does not enforce.\citep{hazra2024dm} Febrer \emph{et al.}~developed Graph2Mat, a graph-based model that predicts density matrices across the QM9 molecules without constraining the number of electrons.\citep{febrer2025graph2mat, ramakrishnan2014qm9, ruddigkeit2012gdb17} Hazra \emph{et al.}~trained neural networks on the Kohn--Sham density matrices of three molecules and rescaled the predictions to the correct number of electrons before using them as initial guesses for SCF calculations.\citep{hazra2024dm} Shao \emph{et al.}~learned the density matrices of individual molecules from the external potential with kernel ridge regression and imposed Aufbau occupations on the predictions,\citep{shao2023rdm} and a follow-up kernel study improved the data efficiency.\citep{rana2025scfrdm} Zhang \emph{et al.}~constructed a linear equivariant model of the Kohn--Sham density matrix and retracted its predictions onto the manifold of idempotent matrices.\citep{zhang2025ksdm} Yescas-Ramos \emph{et al.}~trained a PhiSNet-based model in a two-stage protocol with penalties on the trace and idempotency, and then rescaled and purified its predictions before starting the SCF.\citep{yescasramos2026dmphisnet, mcweeny1960} In these models, idempotency is either left unconstrained, imposed after prediction, or added as a penalty, so the training loss is evaluated on a matrix that is not required to satisfy it. Moreover, the models that enforce idempotency have been trained on only one or a few molecules, not on a dataset of many distinct molecules such as QM9.

Beyond the mean field, ML models have been developed for several quantities that encode electron correlation. In many-body perturbation theory, models have been trained to predict $GW$ quasiparticle energies, either directly or as eigenvalues of a learned effective Hamiltonian,\citep{caylak2021qp, westermayr2021photoemission, knosgaard2022gw, gong2026deephgw} and the dielectric matrices that determine the screening in $GW$ calculations.\citep{zauchner2023mlgw} Other models learn the frequency-dependent self-energy matrix, from which the many-body Green's function follows through the Dyson equation, for molecules\citep{venturella2024mlgf, venturella2025unified, dong2024equivariant, shen2026selfenergy} and solids.\citep{dong2024equivariant, wang2026qsenet, xu2026gwself} Because the one-particle density matrix follows from the Green's function, such models also give access to correlated density matrices.\citep{venturella2025unified} In wavefunction-based correlation methods, ML models have been trained to predict coupled-cluster amplitudes\citep{townsend2019ddccsd, pathirage2026ddccnet, thiede2026mole, burger2026molelambda} and the one- and two-particle reduced density matrices.\citep{shao2023rdm, martinezb2026twordm} More generally, matrices from inexpensive mean-field or semiempirical calculations have also served as inputs rather than targets. Molecular-orbital-based ML expresses the correlation energy as a sum of pair contributions predicted from the Fock, Coulomb, and exchange matrix elements of localized orbitals,\citep{welborn2018mob, cheng2019mobml, husch2021mobml} OrbNet and its equivariant extension predict molecular properties from symmetry-adapted AO features of tight-binding calculations,\citep{qiao2020orbnet, qiao2022orbnetequi} and DeePHF and DeePKS use projections of the density matrix onto atom-centered basis functions as descriptors for a learned energy functional.\citep{chen2020deephf, chen2021deepks}

In this work, we extend the DeepH-E3 network\citep{gong2023deephe3} from the one-particle Hamiltonian to the HF density matrix and, in two exploratory applications, to the correlation density matrix of second-order M{\o}ller--Plesset perturbation theory (MP2)\citep{moller1934} and to the amplitude of an electronically excited state. For the mean-field HF density matrix, we place McWeeny purification\citep{mcweeny1960} in the forward pass of the network, so that the training loss is evaluated on a partially purified matrix and the model concentrates on the occupied subspace that determines the energy. A single model trained on QM9 molecules predicts accurate HF energies, HOMO--LUMO gaps, and dipole moments for unseen molecules, including molecules larger than those seen in training. When used as the initial guess, the predicted density matrix saves two to three SCF cycles relative to the standard minimal-basis guess. Beyond the mean field, the model also learns the virtual--virtual block of the MP2 density matrix, which defines the frozen natural orbitals (FNOs) used to truncate the virtual space in coupled-cluster calculations.\citep{sosa1989, taube2005} Trained on about 100 molecular configurations, the model captures the leading correlating natural orbitals accurately enough that the resulting FNO coupled-cluster singles and doubles (FNO-CCSD) correlation energies closely match those obtained with the exact MP2 density matrix.

Beyond the ground state, we also learn the wavefunction of an electronically excited state. Most ML models of excited states either predict energies, forces, and couplings directly\citep{westermayr2021review, westermayr2019photodynamics, westermayr2020schnarc} or learn a Kohn--Sham, effective, or diabatic Hamiltonian from which the excited states are then computed.\citep{shakiba2024nonadiabatic, wang2025stdaml, cignoni2024excited, srsen2024diabatization} A learned self-energy likewise gives access to both charged and neutral excitations through many-body perturbation theory.\citep{venturella2025unified} Closest to the present work, Liu \emph{et al.}~predicted the excited-state wavefunction itself, using a graph neural network on molecular-orbital inputs to obtain the configuration-interaction coefficients and excitation energies.\citep{liu2025excitedwf} Here, we also predict an excited-state amplitude, namely that of the lowest singlet excitation in configuration interaction singles (CIS),\citep{foresman1992} but in the AO basis. The learning target is the symmetrized transition density matrix, which contains the full amplitude, is independent of the orbital phases, and transforms in the AO basis in the same way as the density matrix. We train the model with a phase-invariant loss to remove the arbitrary global phase that the transition density matrix inherits from the amplitude, and refine the prediction with a single Davidson iteration,\citep{davidson1975} which yields accurate CIS excitation energies for the molecules studied. Analyzing the remaining errors, we find that they arise from nearly degenerate local excitations on distinct chromophores whose order changes with the molecular geometry, and we discuss what this implies for learning electronic structure from molecular geometry alone.

The rest of the paper is organized as follows. Section~\ref{sec:method} introduces the equivariant network and the three targets, namely the HF density matrix with purification in the forward pass, the virtual--virtual block of the MP2 density matrix, and the excitation amplitude with its Davidson refinement. Section~\ref{sec:comp_details} describes the reference data, the training, and the evaluation. Section~\ref{sec:results} presents the results for the three targets, and Sec.~\ref{sec:conclusions} summarizes the work and discusses the limitations of purely geometric models, which point to future directions.
\section{Methods}
\label{sec:method}

The three targets of this work are matrices in an AO basis, and all of them are learned with the same network and loss (Sec.~\ref{sec:network}). Sections~\ref{sec:hf}--\ref{sec:cis} define each target, describe how it is made into a well-posed regression target, and give the quantities computed from the prediction.

\subsection{Equivariant matrix learning}
\label{sec:network}

A model $\bm{f}$ of the atomic positions $\bm{R}$ is equivariant under a group of operations, such as the rotations $SO(3)$, if $\bm{f}(g \cdot \bm{R}) = D(g)\, \bm{f}(\bm{R})$ for every element $g$, where $D(g)$ is a representation of $g$. Matrices in an AO basis, viewed as functions of $\bm{R}$, are equivariant in this sense. The angular part of an AO shell with angular momentum $\ell$ is spanned by the (real) spherical harmonics $Y_\ell^m$, so under a rotation $g$ the block $M^{(\ell_1,\ell_2)}$ of a matrix $M$ that couples shells with angular momenta $\ell_1$ and $\ell_2$ transforms as
\begin{equation}\label{eq:Mblock}
    M^{(\ell_1,\ell_2)} \rightarrow D^{(\ell_1)}(g)\, M^{(\ell_1,\ell_2)}\, D^{(\ell_2)}(g)^{\dagger},
\end{equation}
where $D^{(\ell)}$ is the Wigner D-matrix in the real spherical-harmonic basis.
Flattening the $(2\ell_1+1) \times (2\ell_2+1)$ block row by row into a vector of length $(2\ell_1+1)(2\ell_2+1)$, the flattened block transforms with the Kronecker product $D^{(\ell_1)} \otimes D^{(\ell_2)}$, which the Clebsch--Gordan coefficients $C$ reduce to a direct sum of irreducible representations (irreps),
\begin{equation}\label{eq:cg}
    D^{(\ell_1)} \otimes D^{(\ell_2)} = C \Big[ \bigoplus_{L=|\ell_1-\ell_2|}^{\ell_1+\ell_2} D^{(L)} \Big] C^{\dagger} .
\end{equation}
Each block therefore decomposes into irreps with $L = |\ell_1-\ell_2|, \dots, \ell_1+\ell_2$, which an equivariant network can predict directly.

We use the DeepH-E3 network of Gong \emph{et al.},\citep{gong2023deephe3} an $E(3)$-equivariant message-passing network that is built on the \texttt{e3nn} library\citep{geiger2022e3nn} and was developed to predict Kohn--Sham Hamiltonians of solids. In DeepH-E3, the molecule is represented as a graph whose nodes are atoms and whose edges connect pairs of atoms within a cutoff radius. Each node is initialized with a learned embedding of its element, a vector of $n_{\mathrm{emb}}$ scalar features (the embedding dimension). Each edge is described by a radial basis expansion of the interatomic distance and by the real spherical harmonics of the bond direction up to a maximum angular momentum $l_{\max}$, which sets the angular resolution with which the local environment is resolved. A stack of message-passing layers then updates the node and edge features. These features are stored as direct sums of irreps, written, e.g., as \texttt{40x0e+40x1o+40x2e}: 40 channels each of even scalars ($L = 0$), odd vectors ($L = 1$), and even rank-2 features ($L = 2$), where ``e'' and ``o'' denote the parity under inversion. We refer to these as the hidden irreps and to the number of channels per irrep as the hidden width. The features are combined through Clebsch--Gordan tensor products, so that every layer is equivariant by construction. Finally, the features of each atom pair are mapped by linear layers onto the irreps of Eq.~\eqref{eq:cg} and converted into the corresponding matrix block. The main hyperparameters are thus the embedding dimension, the hidden irreps (width and maximum $L$), $l_{\max}$, the number of layers, and the cutoff radius. Larger embeddings and hidden widths increase the expressiveness of the network, while larger $l_{\max}$ and maximum $L$ allow it to resolve finer angular structure, at a higher computational cost.

Like the Hamiltonian, the three target matrices transform under rotations according to Eq.~\eqref{eq:Mblock}, so the same network architecture can be applied to them. Unless stated otherwise, the models are trained with the loss
\begin{equation}\label{eq:loss}
    \mathscr{L} = \frac{1}{N}\sum_{i=1}^{N} \mathscr{L}_i, \qquad \mathscr{L}_i = \frac{\lVert M_i^{\mathrm{pred}} - M_i^{\mathrm{ref}} \rVert_F}{\sqrt{\nao_i}},
\end{equation}
where $i$ runs over the $N$ molecules in a batch and $\nao_i$ is the number of AOs of molecule $i$. With this normalization, the loss is size-intensive, $\mathscr{L}_i(M \oplus M) = \mathscr{L}_i(M)$ for two non-interacting copies of a system, so molecules of different sizes contribute comparably to the gradient.

\subsection{Hartree--Fock density matrix}
\label{sec:hf}

For a closed-shell single determinant, the density matrix $P$ in the AO basis satisfies the idempotency condition $PSP = 2P$, where $S$ is the AO overlap matrix. The loss function defined in \cref{eq:loss} does not enforce this condition, so the raw model output is not idempotent and gives large errors in the predicted energy and other properties. We therefore apply McWeeny purification,\citep{mcweeny1960}
\begin{equation}\label{eq:mcweeny}
    P \leftarrow \tfrac{1}{2}\big( 3\,PSP - PSPSP \big),
\end{equation}
which drives the matrix toward idempotency without changing its natural orbitals. Because Eq.~\eqref{eq:mcweeny} involves only matrix products, we include $n_{\mathrm{iter}}$ steps of it in the forward pass, so that the loss of Eq.~\eqref{eq:loss} is evaluated on the purified matrix and its gradient propagates through the purification. Training proceeds in two stages, first without purification and then with it, starting from the best checkpoint of the first stage. We use $n_{\mathrm{iter}} = 2$ throughout, for reasons given in Sec.~\ref{sec:res-hf-hparam}.

The observables are computed after the model output has been purified to convergence with Eq.~\eqref{eq:mcweeny} in a post-processing step. The HF energy is given by
\begin{equation}\label{eq:hfenergy}
    E = \tfrac{1}{2}\,\mathrm{Tr}\big[ P\, ( H^{\mathrm{core}} + F(P) ) \big] + E_{\mathrm{nuc}},
\end{equation}
where $H^{\mathrm{core}}$ is the one-electron (core) Hamiltonian, $F(P)$ is the Fock matrix built from $P$, and $E_{\mathrm{nuc}}$ is the nuclear repulsion energy. The dipole moment is given by
\begin{equation}\label{eq:dipole}
    \bm{\mu} = -\mathrm{Tr}\big[ P\, \bm{d} \big] + \sum_A Z_A \bm{R}_A,
\end{equation}
where $\bm{d}$ are the AO dipole integrals, and $Z_A$ and $\bm{R}_A$ are the charge and position of nucleus $A$. The HOMO--LUMO gap $\Delta_{\mathrm{HL}} = \varepsilon_{N/2+1} - \varepsilon_{N/2}$ follows from the orbital energies obtained by solving
\begin{equation}\label{eq:roothaan}
    F(P)\, C = S\, C\, \bm{\varepsilon},
\end{equation}
where $N$ is the number of electrons. The predicted density matrix can also serve as the initial guess for an SCF calculation. Provided that the SCF converges to the same solution, the result is then identical to that of a conventional calculation, so this use introduces no approximation and changes only the cost. We measure the cost by the relative iteration count\citep{liu2025transferable} (RIC), defined as the number of SCF cycles needed from the predicted guess divided by the number needed from the default minimal-basis atomic-density (\texttt{minao}) guess of PySCF.

\subsection{Correlated density matrix}
\label{sec:mp2}

Beyond the mean-field approximation, we learn the virtual--virtual block of the (unrelaxed) MP2 density matrix.\citep{moller1934} In the canonical molecular-orbital (MO) basis, it is
\begin{equation}\label{eq:mp2vv}
\begin{aligned}
    \Pvv_{ab} &= 2 \sum_{ij}^{N_{\mathrm{occ}}} \sum_{c}^{N_{\mathrm{vir}}} t_{ijac}^{*}\big( 2\,t_{ijbc} - t_{ijcb} \big), \\
    t_{ijab} &= \frac{\langle ij \mid ab \rangle}{\varepsilon_i + \varepsilon_j - \varepsilon_a - \varepsilon_b},
\end{aligned}
\end{equation}
where $i,j$ label occupied orbitals, $a,b,c$ label virtual orbitals, and $\varepsilon$ are the orbital energies. Because $\Pvv$ is not idempotent (its eigenvalues are small, fractional occupation numbers), no purification is applied and training has a single stage. Transforming to the AO basis with the MO coefficients $C_{\mu a}$ of the virtual orbitals,
\begin{equation}\label{eq:vvao}
    \Pvv_{\mu\nu} = \sum_{ab} C_{\mu a}\, \Pvv_{ab}\, C_{\nu b}^{*},
\end{equation}
gives a symmetric matrix that transforms as in Eq.~\eqref{eq:Mblock} and is learned with the loss of Eq.~\eqref{eq:loss}.

The prediction is used to truncate the virtual space of a coupled-cluster calculation.\citep{sosa1989, taube2005} Projecting it onto the virtual MO basis, $(S C_v)^{\top} \Pvv (S C_v)$, and diagonalizing the result gives the natural orbitals (NOs) and their occupation numbers $n_1 \ge n_2 \ge \cdots \ge n_{N_{\mathrm{vir}}}$.
The first $m$ NOs are retained, where $m$ is the smallest integer for which\citep{landau2010fno}
\begin{equation}\label{eq:fnoeta}
    \sum_{a=1}^{m} n_a \ge \eta \sum_{a=1}^{N_{\mathrm{vir}}} n_a .
\end{equation}
CCSD is then performed in this reduced virtual space, giving the correlation energy $\Eccsd$, and the correction $\dEmp = E^{\mathrm{MP2}}_{\mathrm{corr}}(\mathrm{full}) - E^{\mathrm{MP2}}_{\mathrm{corr}}(\mathrm{truncated})$ accounts for the discarded orbitals at the MP2 level. The reported quantity is the corrected CCSD correlation energy, $\Eccsd + \dEmp$.

\subsection{Excitation amplitude}
\label{sec:cis}

Within the Tamm--Dancoff approximation (TDA) on a Hartree--Fock reference, which is equivalent to CIS,\citep{foresman1992, hirata1999} the singlet excitations of a closed-shell molecule are the eigenvectors of
\begin{equation}\label{eq:tda}
    A_{ia,jb} = (\varepsilon_a - \varepsilon_i)\,\delta_{ij}\delta_{ab} + 2\langle ij \mid ab \rangle - \langle ia \mid jb \rangle,
\end{equation}
where $i,j$ label occupied and $a,b$ virtual orbitals. We write the eigenpairs as
\begin{equation}
    A X_n = \omega_n X_n, \qquad n = 1, 2, \dots,
\end{equation}
with $\omega_1 \le \omega_2 \le \cdots$, so that $\omega_n$ is the excitation energy of the $n$-th excited singlet state S$_n$. The target is the amplitude $X\equiv X_1$ of the lowest excitation. This amplitude cannot be learned directly by an equivariant network. It is an $N_{\mathrm{occ}} \times N_{\mathrm{vir}}$ array in the MO basis, which does not transform as in Eq.~\eqref{eq:Mblock}. It also depends on the phase of each MO and on the choice of orbitals within degenerate sets, and, as an eigenvector, it is defined only up to a global phase. We address these problems in three steps, each correcting a failure of the previous one. The first step learns two matrices quadratic in $X$ with two networks (Sec.~\ref{sec:cis-dual}), the second learns one matrix linear in $X$ (Sec.~\ref{sec:cis-tsym}), and the third refines the prediction with the exact TDA operator (Sec.~\ref{sec:cis-refine}).

\subsubsection{Independent particle--hole model}
\label{sec:cis-dual}

In the independent particle--hole (IPH) model, the hole and particle density matrices of the excitation are learned separately in the AO basis,
\begin{equation}\label{eq:dblocks}
    \Doo = C_o \big( X X^{\top} \big) C_o^{\top}, \qquad \Dvv = C_v \big( X^{\top} X \big) C_v^{\top},
\end{equation}
where $C_o$ and $C_v$ are the MO coefficients of the occupied and virtual orbitals. Both matrices are independent of the global phase of $X$ and of the MO phases. They are symmetric, transform as in Eq.~\eqref{eq:Mblock}, and are learned by two separate networks with the loss of Eq.~\eqref{eq:loss}.

For the readout, each prediction is projected onto the MO basis as $(S C_o)^{\top} \Doo (S C_o)$ or $(S C_v)^{\top} \Dvv (S C_v)$ and diagonalized. For exact inputs, the eigenvectors $u_k$ and $v_k$ are the hole and particle natural transition orbitals (NTOs),\citep{martin2003} and the two sets of eigenvalues are equal. Pairing $u_k$ with $v_k$ in order of decreasing eigenvalue gives the orthonormal trial amplitudes
\begin{equation}
    X^{(k)} = u_k v_k^{\top}, \qquad k = 1, \dots, m,
\end{equation}
where $m$ is set by a threshold on the eigenvalues. The TDA matrix is diagonalized in their span,
\begin{equation}\label{eq:ritz}
    H_{kl} = \big\langle X^{(k)} \big| A \big| X^{(l)} \big\rangle, \qquad \omega^{\mathrm{pred}} = \lambda_{\min}(H),
\end{equation}
and the lowest eigenvalue is a variational upper bound to $\omega_1$.

The IPH model, however, discards the correspondence between holes and particles. With the singular value decomposition $X = \sum_k \sigma_k u_k v_k^{\top}$, the two products are
\begin{equation}
XX^{\top} = \sum_k \sigma_k^2 u_k u_k^{\top}, \qquad X^{\top}X = \sum_k \sigma_k^2 v_k v_k^{\top}.
\end{equation}
Each retains one set of NTOs, but neither records which hole belongs to which particle, so the pairing must be inferred by matching the eigenvalues of the two predictions. When the two lowest excitations are nearly degenerate and their order changes with geometry, the two networks may predict the hole of one excitation and the particle of the other. The resulting mismatched hole--particle pair does not correspond to either state and has an energy far above $\omega_1$. More data or larger models improve each prediction but do not by themselves make the two predictions consistent.

\subsubsection{Transition density matrix model}
\label{sec:cis-tsym}

To remove the hole--particle mismatch of the IPH model, the transition density matrix (TDM) model learns a single matrix that is linear in $X$ and therefore retains the hole--particle correspondence. Its target is the symmetrized AO transition density matrix
\begin{equation}\label{eq:tsym}
    \Tsym = C_o X C_v^{\top} + C_v X^{\top} C_o^{\top}.
\end{equation}
Up to normalization, $C_o X C_v^{\top}$ is the one-particle transition density matrix between the ground state and the excited state, and $\Tsym$ is its symmetric part. For the real orbitals and amplitudes used here, the transition density $\rho_{0n}(\bm{r})$ and the transition dipole moment depend only on this symmetric part, so $\Tsym$ carries the complete one-particle description of the transition. $\Tsym$ is a symmetric $\nao \times \nao$ matrix and is independent of the MO phases.
The amplitude is recovered exactly by the back-projection
\begin{equation}\label{eq:backproj}
    \hat{X} = (S C_o)^{\top}\, \Tsym\, (S C_v),
\end{equation}
because $C_o^{\top} S C_o = I$, $C_v^{\top} S C_v = I$, and $C_o^{\top} S C_v = 0$, so the second term in Eq.~\eqref{eq:tsym} vanishes. The back-projected prediction $\hat{X}$ is a single amplitude. As a result, the left and right singular vectors of $\hat{X}$ necessarily belong to the same excitation, and a hole--particle mismatch cannot occur.

One difference from the density matrices concerns parity. If an operation $g$ leaves the geometry unchanged, $g \cdot \bm{R} = \bm{R}$, equivariance requires $\bm{f}(\bm{R}) = D(g)\, \bm{f}(\bm{R})$. The density matrices, including $\Doo$ and $\Dvv$, are totally symmetric and always satisfy this condition, whereas $\Tsym$ transforms according to the symmetry of the excitation. For an excitation that is odd under $g$, $D(g)\, \Tsym\, D(g)^{\top} = -\Tsym$, and the condition forces $\Tsym = 0$.
This is the case for, e.g., \ce{H2O}, which, as a triatomic molecule, is planar in every configuration and whose lowest excitation is odd under reflection through the molecular plane. An $O(3)$-equivariant network, which is also equivariant under reflections, therefore cannot represent this target. We instead use the $SO(3)$-equivariant form of DeepH-E3, in which the odd hidden irreps are relabeled as even ($n \times 1o \rightarrow n \times 1e$), so that reflections impose no condition. This gives up the parity selection rules without restricting the functions the network can represent. Proper rotations that leave a geometry unchanged (e.g., a $60^\circ$ rotation of benzene about its $C_6$ axis) would impose the same condition, but they do not occur in the thermally sampled configurations studied in this work.

Because $\Tsym$ is linear in $X$, it inherits the arbitrary global phase of the eigenvector. For the real orbitals and amplitudes considered in this work, this phase reduces to a sign, $\pm 1$, which we remove in the loss function by replacing $\mathscr{L}_i$ of Eq.~\eqref{eq:loss} with the phase-invariant form
\begin{equation}\label{eq:signloss}
    \mathscr{L}_i = \frac{\min \big\{ \lVert \hat{T}_i + T_i \rVert_F, \; \lVert \hat{T}_i - T_i \rVert_F \big\}}{\sqrt{\nao_i}},
\end{equation}
where $\hat{T}_i$ and $T_i$ are the predicted and reference transition density matrices of molecule $i$.

\subsubsection{Energy readout and refinement}
\label{sec:cis-refine}

The excitation energy is computed from the back-projected prediction as the Rayleigh quotient
\begin{equation}\label{eq:rayleigh}
    \omega^{\mathrm{pred}} = \frac{\langle \hat{X} | A | \hat{X} \rangle}{\langle \hat{X} | \hat{X} \rangle} \; \ge \; \omega_1 .
\end{equation}
The error in $\omega^{\mathrm{pred}}$ is second order in the error of the amplitude, but the prefactor can be large. Writing the prediction as $\hat{X} = \cos\theta\, X_1 + \sin\theta\, Y$, where $X_1$ and $Y$ are orthogonal and of unit norm, gives
\begin{equation}\label{eq:rqerror}
    \omega^{\mathrm{pred}} - \omega_1 = \sin^2\theta \, \big( \langle Y | A | Y \rangle - \omega_1 \big).
\end{equation}
The prefactor $\langle Y | A | Y \rangle - \omega_1$ is the excitation energy of the error component $Y$ measured from $\omega_1$. It is small if $Y$ consists mainly of the next few excitations, but it can reach several to tens of electronvolts if $Y$ contains contributions from high-lying excitations, whose energies are set by the orbital-energy differences on the diagonal of $A$. Errors spread over many such directions are therefore strongly amplified: for example, a prediction with $\cos\theta = 0.99$ ($\sin^2\theta \approx 0.02$) whose error component lies on average 10~eV above $\omega_1$ has an energy error of 0.2~eV. We remove most of these high-lying components with the Davidson method,\citep{davidson1975} passing $\hat{X}$ as the initial guess to the TDA solver of PySCF.\citep{sun2018pyscf, sun2020pyscf} We denote the number of Davidson iterations by $k$, so that $k = 0$ gives the Rayleigh quotient of Eq.~\eqref{eq:rayleigh}. Each iteration costs one product of $A$ with a trial vector, which is comparable to a Fock build.

When the two lowest excitations are close in energy, the refinement converges only slowly toward the lower one. A prediction that lies closer to the second excitation $X_2$ may first converge toward $\omega_2$ and retain an error close to the gap $\omega_2 - \omega_1$ for several Davidson iterations. We examine this state-selection problem in Sec.~\ref{sec:res-cis}.
\section{Computational Details}
\label{sec:comp_details}

\begin{table*}[tb]
\caption{Network hyperparameters. Irreps follow the e3nn and DeepH-E3 notation; $l_{\max}$ is the maximum angular momentum of the edge spherical harmonics. For the small molecules, structure counts are per molecule. Learning rates are initial values; for $P$, they are given for Stages~1 and 2. The IPH model uses two networks of the listed size.}
\label{tab:arch}
\begin{ruledtabular}
\begin{tabular}{lcccccccccc}
\multirow{2}{*}{Target, data} & \multicolumn{3}{c}{Number of structures} & \multirow{2}{*}{Embed.} & \multirow{2}{*}{Hidden irreps} & \multirow{2}{*}{Layers} & \multirow{2}{*}{$l_{\max}$} & \multirow{2}{*}{Learning rate} & \multirow{2}{*}{Batch} & \multirow{2}{*}{Params} \\
\cline{2-4}
 & Training & Validation & Test & & & & & & & \\
\hline
$P$, small mol. & 400 & 50 & 50 & $64$ & 40x0e+40x1o+40x2e & 3 & 2 & $10^{-3}$, $10^{-4}$ & 4 & 259K \\
$P$, QM9 & 3199 & 356 & 400 & $64$ & 20x0e+20x1o+20x2e+20x3o & 3 & 3 & $10^{-3}$, $10^{-4}$ & 8 & 438K \\
$\Pvv$, aspirin & 1260 & 140 & 100 & $64$ & 20x0e+20x1o+20x2e+20x3o & 3 & 3 & $10^{-3}$ & 4 & 407K \\
IPH ($\Doo$, $\Dvv$) & 400 & 50 & 50 & $16$ & 40x0e+40x1o+40x2e+40x3o & 3 & 3 & $10^{-3}$ & 4 & 1M \\
TDM ($\Tsym$) & 400 & 50 & 50 & $16$ & 40x0e+40x1e+40x2e+40x3e & 3 & 3 & $10^{-3}$ & 4 & 1M \\
\end{tabular}
\end{ruledtabular}
\end{table*}

\subsection{Reference data}
\label{sec:data}

All reference matrices are computed with PySCF\citep{sun2018pyscf, sun2020pyscf, sun2026pyscf} in the cc-pVDZ basis set\citep{dunning1989} on a spin-restricted Hartree--Fock (RHF) reference.

\emph{Small molecules.} The small molecules are \ce{H2O}, \ce{H2O2}, \ce{CH3OH}, \ce{CH3NH2}, and the glycine monomer, dipeptide, and tripeptide, denoted Gly, Gly$_2$, and Gly$_3$ (10, 17, and 24 atoms, respectively). For each molecule, a 100-ps molecular dynamics trajectory is run at 500~K with forces from the extended tight-binding (xTB) method\citep{Bannwarth19JCTC,bannwarth2021xtb} and a time step of 1~fs. Taking every 200th frame gives 500 configurations, which are split into training, validation, and test sets (Table~\ref{tab:arch}).
The HF density matrix is learned for Gly, Gly$_2$, Gly$_3$, \ce{CH3OH}, and \ce{CH3NH2}, and the CIS amplitude for \ce{H2O}, \ce{H2O2}, \ce{CH3OH}, \ce{CH3NH2}, Gly, Gly$_2$, and Gly$_3$.

\emph{QM9.} The HF density matrix is computed at the equilibrium geometries of QM9.\citep{ramakrishnan2014qm9, ruddigkeit2012gdb17}
Restricting the set to molecules with one to seven heavy atoms and excluding fluorine-containing species leaves 3955 molecules.
Fluorine occurs in only 2163 of the 133\,885 QM9 molecules and in 38 of the 3993 molecules with up to seven heavy atoms, too few to describe its chemical environments reliably, and fluorine-containing molecules have also been excluded in earlier QM9-based studies.\citep{williams2025hessianqm9, gao2025egxc}
The selected molecules thus contain only H, C, N, and O, as do the small molecules and aspirin.
A fixed test set is drawn from these molecules, stratified by heavy-atom count (10, 40, 110, and 240 molecules with four to seven heavy atoms); the 17 molecules with three or fewer heavy atoms are all kept for training.
The remaining molecules are split 9:1 into training and validation sets, independently for each run.
Data-efficiency series use nested training subsets of 400, 800, and 1600 molecules, i.e., each smaller subset is contained in the next larger one, so that larger training sets only add molecules. Extrapolation in size is tested on 1000 molecules with eight or nine heavy atoms that are never used for training, and fine-tuning draws on a disjoint pool of 4000 such molecules, of which 400 to 3200 are used.

\emph{Aspirin.} The MP2 virtual--virtual density matrix $\Pvv$ is computed for the 1500 aspirin configurations of the coupled-cluster subset of MD17.\citep{chmiela2017md17, chmiela2018sgdml} A fixed test set is held out, and the remaining configurations are split into training and validation sets for each run. Data-efficiency series use nested training subsets (defined as above) ranging from 50 configurations to the full training set.

\emph{Excitation amplitudes.} For each small-molecule configuration, the amplitude $X$ of the lowest singlet excitation is obtained from a TDA calculation on the RHF reference, with the 1s orbitals of C, N, and O frozen and all virtual orbitals included.

\subsection{Networks and training}
\label{sec:training}

All models are DeepH-E3 networks (Sec.~\ref{sec:network}), implemented in PyTorch\citep{paszke2019pytorch} with e3nn,\citep{geiger2022e3nn} and their hyperparameters are listed in Table~\ref{tab:arch}. The neighbor cutoff for all models is 15~\AA. The TDM model uses the $SO(3)$ variant with relabeled hidden irreps (Sec.~\ref{sec:cis}); all other models keep the natural $O(3)$ labels. Parameters are optimized with the adaptive moment estimation (Adam) algorithm\citep{kingma2015adam} ($\beta_1 = 0.9$, $\beta_2 = 0.999$), and the learning rate is reduced when the validation loss plateaus.

The HF density matrix is trained in two stages (Sec.~\ref{sec:hf}). Stage~1 runs for up to 1000 epochs without purification, and Stage~2 continues from the best Stage-1 weights with $n_{\mathrm{iter}} = 2$ McWeeny steps in the forward pass.
All other targets are trained in a single stage without purification. For the excitation amplitude, a separate model is trained for each molecule, with $\Doo$ and $\Dvv$ learned by two independent networks in the IPH model and $\Tsym$ learned by a single network with the phase-invariant loss of Eq.~\eqref{eq:signloss} in the TDM model.

Every setting is trained in three independent runs with different random seeds, and the reported errors are pooled over runs and test structures.
Unless stated otherwise, error bars in the figures span the lowest and highest mean absolute error (MAE) among the three runs.
Training was carried out on NVIDIA A100 GPUs.

\subsection{Evaluation}
\label{sec:evaluation}

\emph{HF density matrix.} Each predicted matrix is purified by iterating Eq.~\eqref{eq:mcweeny} to convergence, and the observables of Eqs.~\eqref{eq:hfenergy}--\eqref{eq:roothaan} are computed from the result with PySCF. Errors are reported in $\kcalmolatom$ for the energy, eV for the gap, and debye for the dipole moment. For the RIC, the RHF calculations started from the purified prediction and from the \texttt{minao} guess use identical settings.

\emph{MP2 virtual--virtual density matrix.} The predicted $\Pvv$ is passed through the FNO readout of Sec.~\ref{sec:mp2}. The retained occupation fraction $\eta$ is $0.995$ unless stated otherwise, and CCSD is run in the truncated virtual space. Errors in $\Eccsd + \dEmp$ are computed relative to the same FNO-CCSD calculation with the exact $\Pvv$ and are reported per heavy atom (13 for aspirin).

\emph{Excitation amplitude.} The excitation energies are evaluated with the PySCF response kernel. In the IPH model, NTO pairs with eigenvalues above $10^{-5}$ are retained in Eq.~\eqref{eq:ritz}. In the TDM model, the Davidson refinement of Sec.~\ref{sec:cis-refine} uses $k = 1$ unless stated otherwise. As a learning-free reference, we use the default initial guess of the PySCF TDA solver, a unit vector on the HOMO$\to$LUMO single excitation. At $k = 0$, its energy is the corresponding Rayleigh quotient (the diagonal element of $A$ for this excitation), which, as implemented, costs one product of $A$ with a trial vector, the same as the $k = 0$ readout of the TDM model; further Davidson iterations from this guess give the standard convergence profile against which the TDM prediction is compared.

To characterize state selection, each prediction is compared with the amplitudes $X_1$ and $X_2$ of the two lowest reference states, S$_1$ and S$_2$. Its similarity to each reference state is measured by the cosine
\begin{equation}\label{eq:cosx}
    \cos_n = \frac{\big| \langle \hat{X}, X_n \rangle_F \big|}{\lVert \hat{X} \rVert_F\, \lVert X_n \rVert_F}, \qquad n = 1, 2,
\end{equation}
where the absolute value removes the global phase. A prediction is assigned to a reference state when its leading hole and particle NTOs both overlap most with those of that state, and is counted as a hole--particle mismatch (Sec.~\ref{sec:cis-dual}) when they point to different states. In the TDM model, this assignment coincides with the larger $\cos_n$ at $k = 0$ and 1.
\section{Results}
\label{sec:results}

\subsection{Hartree--Fock density matrix}
\label{sec:res-hf}

\begin{figure*}[tbp]
    \centering
    \includegraphics[width=7in]{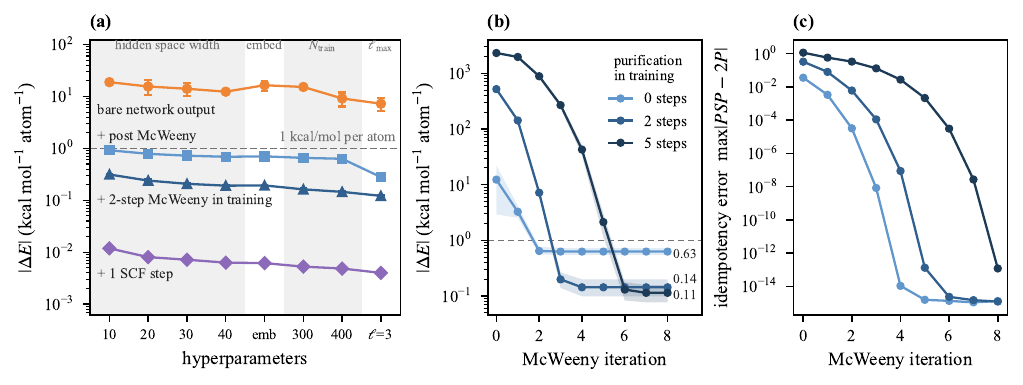}
    \caption{Energy errors of the predicted HF density matrix of Gly and the effect of McWeeny purification. (a) Errors of eight models of increasing complexity. From top to bottom, the curves start from the bare network output and successively add post-processing purification to convergence, two purification steps in training, and one SCF cycle. Error bars are standard deviations over three runs. (b) Energy and (c) idempotency errors during post-processing purification, starting from the raw outputs of the models trained with 0, 2, and 5 purification steps. Curves are averages over the test structures of one run, and bands in (b) span the 10th to 90th percentiles. Numbers give the converged errors, and dashed lines mark 1~$\kcalmolatom$.}
    \label{fig:hf-purification}
\end{figure*}

We assess the predicted HF density matrix in three steps. We first examine how the model hyperparameters and the purification affect the energy, using the glycine monomer as a test case. We then fine-tune models trained on one molecule to a molecule that contains a new element or more atoms. Finally, we train a single model across QM9, test it on molecules with more heavy atoms than any training molecule, and use its predictions as initial guesses for SCF calculations. Throughout, we distinguish three levels of post-processing of the model output: the raw prediction, the prediction after post-processing purification to convergence (``purified''), and the result of one additional SCF cycle started from the purified prediction (``+1 SCF''), which costs one Fock build. All properties, i.e.,~the energy, the HOMO--LUMO gap, and the dipole moment, are computed from the purified prediction unless stated otherwise.

\subsubsection{Hyperparameters and purification}
\label{sec:res-hf-hparam}

To establish how the accuracy depends on the model hyperparameters and on purification, we train eight models of increasing complexity on Gly without purification in training ($n_{\mathrm{iter}} = 0$). Starting from a small model, each model enlarges one hyperparameter of the previous one (Sec.~\ref{sec:network}): first the hidden width, then the embedding dimension, then the number of training structures, and finally $l_{\max}$. For each model, Fig.~\ref{fig:hf-purification}(a) shows the energy errors computed from the raw prediction and from the purified prediction, together with the corresponding errors after purification in training and after one SCF cycle discussed below. The raw predictions give energy errors of 7 to 19~$\kcalmolatom$, which decrease only slowly as the model grows and remain far above 1~$\kcalmolatom$ for every model. Purification to convergence removes $>90\%$ of this error, lowering it to 0.3 to 0.9~$\kcalmolatom$. Most of the error of the raw prediction therefore stems from its violation of idempotency, i.e., from errors in the occupation numbers, which purification removes without changing the natural orbitals. Enlarging the model alone does not remove this error, so post-processing purification is needed regardless of the model complexity.

The dominant role of purification suggests that the model should be trained to give an accurate purified matrix rather than an accurate raw output. We therefore include purification in training as well, so that the loss is evaluated on a partially purified matrix. Continuing the training of each model in Fig.~\ref{fig:hf-purification}(a) with two purification steps in the forward pass lowers the purified energy error by another factor of 2 to 4, to 0.1 to 0.3~$\kcalmolatom$. Finally, one SCF cycle from these purified predictions lowers the error by more than another order of magnitude, to 0.004 to 0.012~$\kcalmolatom$.

To gain insight into how purification in training improves the model, Fig.~\ref{fig:hf-purification}(b) and (c) follow the energy and idempotency errors during post-processing purification, starting from the raw outputs of three models trained with 0, 2, and 5 purification steps (400 training structures, $l_{\max} = 2$). For all three models, the idempotency error falls to machine precision within four to eight purification steps, while the energy error levels off at a plateau of 0.63, 0.14, and 0.11~$\kcalmolatom$, respectively. This plateau measures the error in the occupied subspace spanned by the natural orbitals, which purification cannot change. Notably, more purification steps in training make the raw output \emph{worse}, raising its idempotency error from 0.04 to 0.33 and 1.2 and its energy error from about 12 to 500 and 2300~$\kcalmolatom$, yet they lower the final error after purification. This apparent paradox has a simple explanation. With purification in the forward pass, the loss no longer penalizes errors in the occupation numbers that the purification steps remove, so the model is free to let the occupation numbers drift and instead spends its capacity on the occupied subspace, which is the only part of the prediction that determines the purified energy. More purification steps tolerate larger occupation errors and hence lead to a raw output further from idempotency. The gain saturates quickly, however: five steps lower the plateau only slightly compared with two, so we use $n_{\mathrm{iter}} = 2$ in the rest of this work.

For the remaining small-molecule tests, we adopt the hyperparameters of the seventh model in Fig.~\ref{fig:hf-purification}(a) (400 training structures and $l_{\max} = 2$; Table~\ref{tab:arch}), since increasing $l_{\max}$ to 3 brings only a marginal further gain once purification is included in training (0.15 to 0.12~$\kcalmolatom$), even though it more than halves the purified error without it (0.63 to 0.28~$\kcalmolatom$).
All models are trained in two stages with $n_{\mathrm{iter}} = 2$ in Stage~2, and all properties are evaluated after purification to convergence.

\subsubsection{Element and size transferability}
\label{sec:res-hf-transfer}

\begin{figure*}[t]
    \centering
    \includegraphics[width=7in]{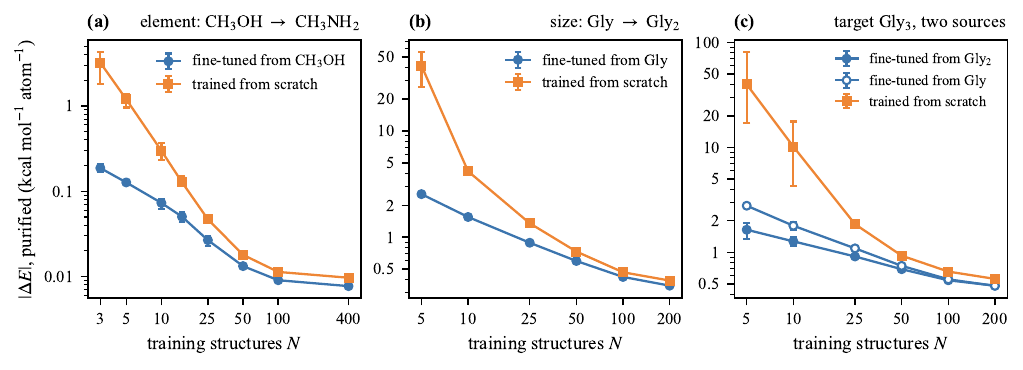}
    \caption{Purified energy errors of fine-tuned models and of models trained from scratch, versus the number of training structures $N$ of the target molecule. (a) Transfer from \ce{CH3OH} to \ce{CH3NH2}, (b) from Gly to Gly$_2$, and (c) to Gly$_3$ from Gly$_2$ and from Gly.}
    \label{fig:hf-transfer}
\end{figure*}

To test whether a model trained on one molecule can serve as a starting point for another, thereby reducing the number of reference calculations needed for the new molecule, we fine-tune a model trained on a source molecule with $N$ structures of a target molecule and compare it with a model trained from scratch on the same $N$ structures. The target contains an element absent from the source in the transfer from \ce{CH3OH} to \ce{CH3NH2}, and more atoms than the source in the transfers among Gly, Gly$_2$, and Gly$_3$. Figure~\ref{fig:hf-transfer} shows the purified energy errors of both models as a function of $N$. In all cases, fine-tuning gives a much lower error when few target structures are available. With $N = 3$ for \ce{CH3NH2} and $N = 5$ for Gly$_2$, the fine-tuned model is nearly $20$ times more accurate than the model trained from scratch [Fig.~\ref{fig:hf-transfer}(a,b)], and it reaches errors below 1~$\kcalmolatom$ with only three structures of \ce{CH3NH2} and 25 structures of Gly$_2$. As expected, the advantage shrinks as $N$ grows, and with 100 or more structures the fine-tuned model is only slightly more accurate. A new element and a larger molecule can therefore both be learned from a handful of structures when a related model is available.

We next ask whether the choice of source matters, using Gly$_3$ as the target and Gly$_2$ or Gly as the source [Fig.~\ref{fig:hf-transfer}(c)]. Like Gly$_3$, Gly$_2$ contains a peptide bond, which Gly lacks. Both sources lower the error far below that of training from scratch at small $N$, by factors of 26 (Gly$_2$) and 14 (Gly) at $N = 5$, and Gly$_2$ gives the lower error up to $N = 100$. The takeaway is that a model trained on smaller molecules that share the structural motifs of the target, here the peptide bond, is the best starting point for a larger molecule.

\subsubsection{QM9}
\label{sec:res-hf-qm9}

\begin{figure*}[tbp]
    \centering
    \includegraphics[width=7in]{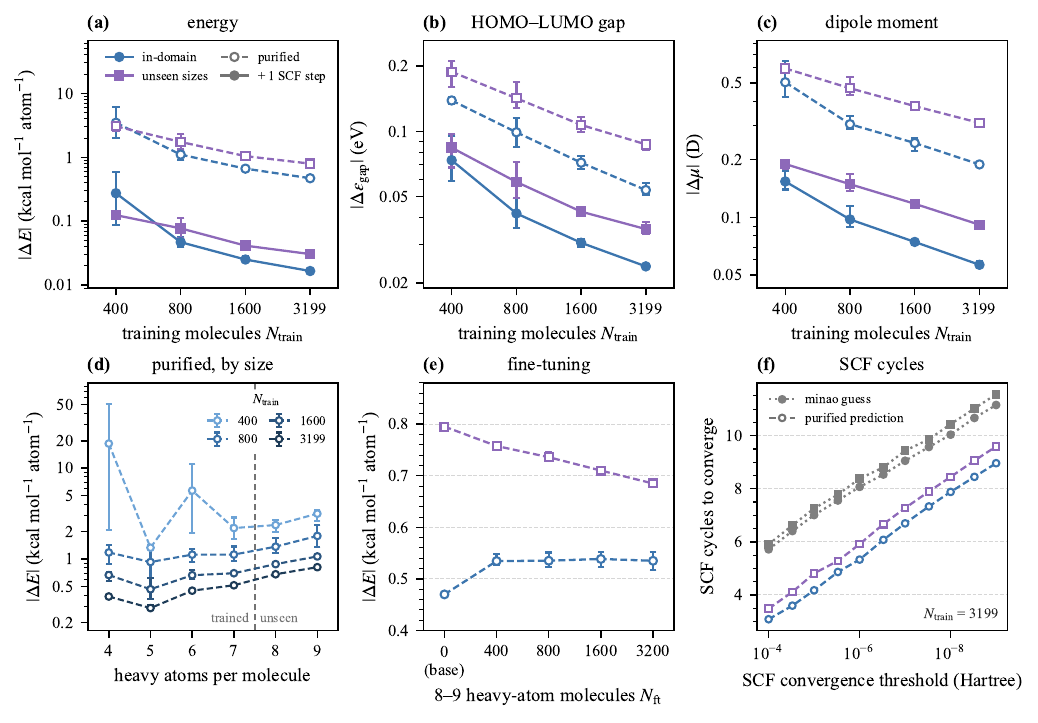}
    \caption{Accuracy of the QM9 model and its use as an SCF initial guess. (a) Energy, (b) HOMO--LUMO gap, and (c) dipole-moment errors versus the number of training molecules $N_{\mathrm{train}}$ for the in-domain test set and for the molecules with eight or nine heavy atoms (unseen sizes), after purification to convergence (open symbols, dashed lines) and after one subsequent SCF cycle (filled symbols, solid lines). (d) Purified energy error versus the number of heavy atoms for different $N_{\mathrm{train}}$. (e) Purified energy errors after fine-tuning the model with $N_{\mathrm{train}} = 3199$ on $N_{\mathrm{ft}}$ molecules with eight or nine heavy atoms. (f) Mean number of SCF cycles from the \texttt{minao} guess (gray) and from the purified prediction of the model with $N_{\mathrm{train}} = 3199$, versus the convergence threshold.}
    \label{fig:hf-qm9}
\end{figure*}

As a more stringent test of the model's ability to treat chemically diverse molecules and to transfer to unseen structures, we train a single model on QM9 molecules with up to seven heavy atoms and test it on unseen molecules of these sizes (in-domain) and on molecules with eight or nine heavy atoms (unseen sizes). Figure~\ref{fig:hf-qm9}(a--c) shows the errors in the energy, the HOMO--LUMO gap, and the dipole moment as functions of the training-set size, both after purification and after one SCF cycle. All errors decrease systematically as the training set grows, without a sign of saturation at the largest training set. At $N_{\mathrm{train}} = 3199$, the purified energy error is 0.47~$\kcalmolatom$ for the in-domain test set and 0.80~$\kcalmolatom$ for the unseen sizes. The gap and dipole errors are 0.054~eV and 0.19~D in-domain, which are already small compared with the reference gaps of 10 to 17~eV and the median reference dipole moment of 2.5~D. One SCF cycle lowers all errors further, to 0.017~$\kcalmolatom$, 0.024~eV, and 0.057~D in-domain.
The unseen sizes follow the same trends with errors larger by a roughly constant factor of $1.5$ for $N_{\mathrm{train}} \ge 800$, so the model transfers to larger molecules with a moderate and predictable loss of accuracy.

One SCF cycle, however, improves the three properties by very different factors: the energy error falls by a factor of about 27, whereas the gap and dipole errors fall by factors of only 2 to 3.5. This difference reflects the variational nature of the HF energy. Because the energy is stationary at the SCF solution with respect to variations of the density matrix that preserve idempotency, its error is second order in the error of the density matrix, whereas the gap and the dipole moment respond to first order. Consistently, the error of the density matrix itself decreases by a factor of about 5 after one SCF cycle, whose square is close to the factor of 27 observed for the energy.

To gain further insight into the transferability, Fig.~\ref{fig:hf-qm9}(d) resolves the purified energy error by the number of heavy atoms. For $N_{\mathrm{train}} = 3199$, the error rises smoothly from about 0.3~$\kcalmolatom$ at five heavy atoms to 0.8~$\kcalmolatom$ at nine, with no jump at the boundary between the training sizes and the unseen sizes. The model therefore extrapolates in size without an abrupt loss of accuracy. We further test whether the remaining extrapolation error can be reduced by adding larger molecules to training. Figure~\ref{fig:hf-qm9}(e) shows the errors after fine-tuning the model on up to 3200 molecules with eight or nine heavy atoms. The error for the unseen sizes decreases only modestly, from 0.80 to 0.69~$\kcalmolatom$, while the in-domain error rises slightly from 0.47 to 0.54~$\kcalmolatom$. This suggests that the remaining error for larger molecules does not stem mainly from the absence of such molecules in training, and that a model trained on small molecules is already a good model for larger ones within the tested QM9 set.

Finally, we examine the use of the predicted density matrix as an SCF initial guess. Figure~\ref{fig:hf-qm9}(f) shows the mean number of SCF cycles needed to converge from the purified prediction and from the \texttt{minao} guess as a function of the convergence threshold. For both test sets, the prediction saves $2$--$3$ cycles at every threshold from $10^{-4}$ to $10^{-9}$~Hartree. The savings are nearly constant because the SCF error decreases nearly exponentially with the number of cycles for the covalent organic molecules near equilibrium geometry in the QM9 set, so the better initial guess removes a fixed number of cycles from the beginning of the iterations, while the asymptotic convergence rate remains that of the SCF algorithm. The relative savings are correspondingly largest for loose thresholds: for the in-domain test set, the RIC (Sec.~\ref{sec:hf}) ranges from 0.54 at $10^{-4}$~Hartree to 0.80 at $10^{-9}$~Hartree, i.e., the number of cycles is reduced by 46\% to 20\%, with slightly smaller reductions (41\% to 17\%) for the unseen sizes. The predicted density matrix is thus most beneficial in applications that require only moderately tight SCF convergence.

\subsection{MP2 virtual--virtual density matrix}
\label{sec:res-mp2}

\begin{figure*}[t]
    \centering
    \includegraphics[width=7in]{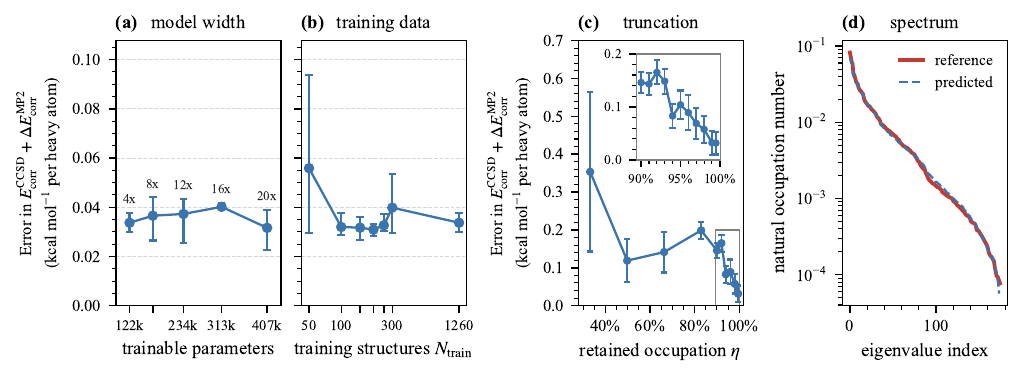}
    \caption{Error of $\Eccsd + \dEmp$ for aspirin with the predicted $\Pvv$, relative to the same FNO-CCSD calculation with the exact $\Pvv$, and the natural-orbital spectrum. (a) Models of increasing width trained on 1260 configurations, labeled by the multiplicity of the hidden irreps, and (b) the smallest model trained on 50 to 1260 configurations, both at $\eta = 0.995$. (c) Error versus the retained occupation fraction $\eta$ (in percent); error bars give the standard deviation over the 100 test configurations. (d) Natural occupation numbers, i.e.,~eigenvalues of the reference and predicted $\Pvv$ in the virtual MO basis, for one test configuration.}
    \label{fig:mp2}
\end{figure*}

As an exploratory step beyond the mean field, we examine whether the same framework can learn a matrix that encodes electron correlation, the virtual--virtual block $\Pvv$ of the MP2 density matrix, and whether the prediction is accurate enough to replace the exact $\Pvv$ in selecting frozen natural orbitals for CCSD (Sec.~\ref{sec:mp2}). We train the model on configurations of aspirin and compare $\Eccsd + \dEmp$ from FNO-CCSD calculations based on the predicted and on the exact $\Pvv$. Figure~\ref{fig:mp2}(a,b) shows this difference at $\eta = 0.995$ as a function of the model width and of the number of training configurations. The difference is 0.03 to 0.04~$\mathrm{kcal}\cdot\mathrm{mol}^{-1}$ per heavy atom, i.e., about 0.4 to 0.5~$\mathrm{kcal}\cdot\mathrm{mol}^{-1}$ for the whole molecule. It is essentially independent of the model width over a more than threefold range of parameter counts and of the number of training configurations from 100 onward, so a small model trained on about 100 configurations suffices for this task.

To assess how the accuracy depends on the degree of truncation, Fig.~\ref{fig:mp2}(c) shows the error as a function of $\eta$. At $\eta = 0.995$, about 147 of the 175 virtual orbitals are retained. As the truncation becomes more aggressive, the error grows only moderately, to about 0.15~$\mathrm{kcal}\cdot\mathrm{mol}^{-1}$ per heavy atom at $\eta = 0.90$, where about 70 orbitals are retained and more than half of the virtual space is discarded, and it stays below 0.4~$\mathrm{kcal}\cdot\mathrm{mol}^{-1}$ per heavy atom even for the most aggressive truncation shown ($\eta \approx 0.33$). The predicted $\Pvv$ therefore supports FNO truncation over a wide range of truncation levels.

To understand why the predicted $\Pvv$ performs well in this task, Fig.~\ref{fig:mp2}(d) compares its natural occupation numbers in the virtual MO basis with the reference ones for one test configuration. The predicted spectrum closely follows the reference over the entire range of occupation numbers, which spans three orders of magnitude. The largest occupation number is underestimated by 15\%, and the occupation numbers of all NOs retained at $\eta = 0.995$ agree with the reference to within about 20\%. More important for the FNO readout, the cumulative occupation, which determines how many NOs are retained, is reproduced closely: for this configuration, the predicted and the reference $\Pvv$ both retain 147 NOs at $\eta = 0.995$, and they retain 73 and 70 NOs, respectively, at $\eta = 0.90$. The model thus captures the leading correlating NOs, which describe the dominant pair correlations and account for most of the correlation energy, and the remaining errors in the individual occupation numbers change the truncated space only slightly. In addition, the $\dEmp$ correction recovers at the MP2 level the correlation energy of the discarded NOs, which further reduces the sensitivity of $\Eccsd + \dEmp$ to the precise choice of the truncated space.

These results show that the equivariant machinery used for mean-field density matrices also learns a correlated density matrix, here from only about 100 reference calculations, which complements models that learn correlated reduced density matrices\citep{shao2023rdm, martinezb2026twordm} or obtain them from a learned self-energy.\citep{venturella2025unified} While the present application to FNO selection is meant as a proof of principle, the same approach could be applied to other correlated one-particle density matrices, e.g., relaxed MP2 or coupled-cluster densities for molecular properties, and to larger basis sets, where FNO truncation is most beneficial.

\subsection{Excitation amplitudes}
\label{sec:res-cis}

\begin{figure}[tbp]
    \centering
    \includegraphics[width=3.5in]{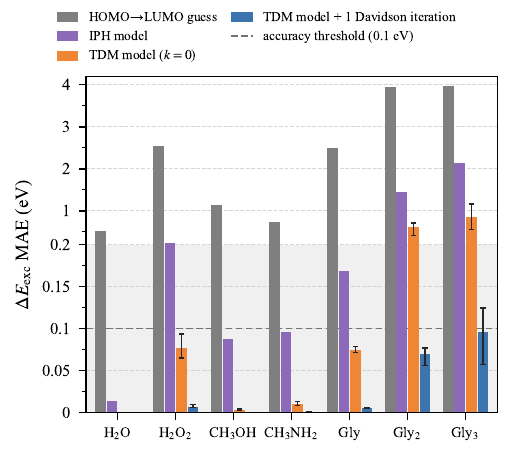}
    \caption{MAE of the lowest excitation energy for the seven molecules, from the HOMO$\to$LUMO guess, the IPH model, and the TDM model before ($k = 0$) and after one Davidson iteration ($k = 1$). The shaded and unshaded parts of the vertical axis use two different linear scales. Values too small to be seen here appear on a logarithmic scale in Fig.~\ref{fig:cis-ritz}, and the dashed line marks 0.1~eV.}
    \label{fig:cis-overview}
\end{figure}

\begin{figure*}[tbp]
    \centering
    \includegraphics[width=7in]{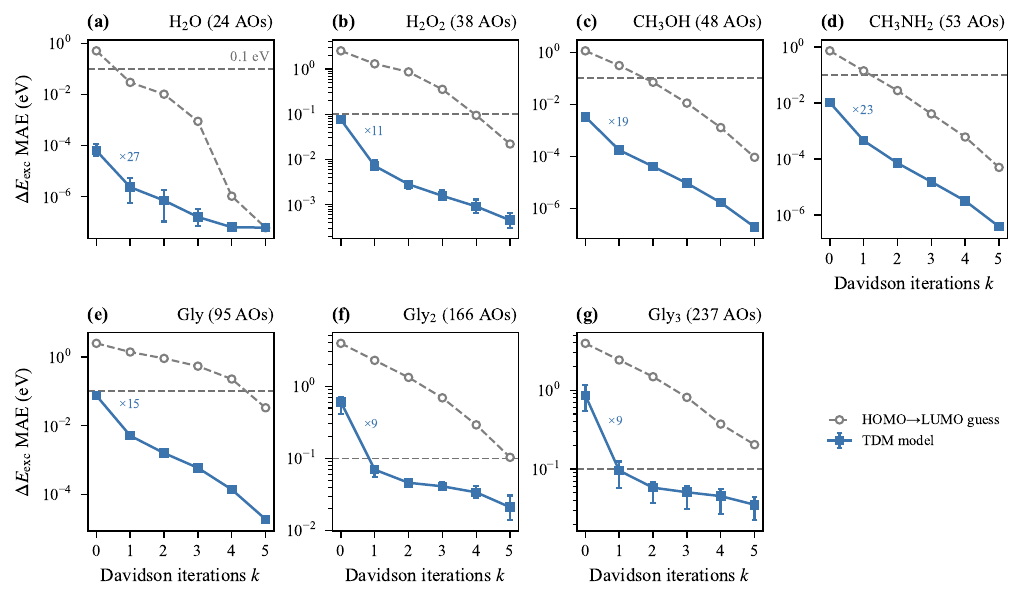}
    \caption{MAE of $\Delta E_{\mathrm{exc}} = E^{\mathrm{pred}}_{\mathrm{exc}} - E^{\mathrm{ref}}_{\mathrm{exc}}$ for the lowest excitation versus the number of Davidson iterations $k$, started from the TDM prediction and from the HOMO$\to$LUMO guess (the standard guess). Blue labels give the factor by which one iteration lowers the MAE of the prediction, and horizontal dashed lines mark 0.1~eV.}
    \label{fig:cis-ritz}
\end{figure*}

As an exploratory extension of the framework to electronically excited states, we learn the CIS amplitude of S$_1$ with the IPH and TDM models of Sec.~\ref{sec:cis}, training a separate model for each of seven molecules, from \ce{H2O} to Gly$_3$. Figure~\ref{fig:cis-overview} summarizes the MAE of the S$_1$ excitation energy for each molecule from the two models and, as a learning-free reference, from the standard HOMO$\to$LUMO guess.
The HOMO$\to$LUMO guess is a poor approximation, with errors of 0.5 to 4~eV, showing the importance of configuration interaction even for S$_1$.
Both models improve upon the HOMO$\to$LUMO guess substantially, and the TDM model is more accurate than the IPH model for every molecule, by factors of 2 to 220 already without refinement. At this level ($k = 0$), the error of the TDM model is below 0.1~eV for the five smallest molecules, whereas it is 0.6 and 0.9~eV for Gly$_2$ and Gly$_3$. With one Davidson iteration ($k = 1$), the MAE falls below 0.1~eV for all seven molecules.

\begin{figure*}[tbp]
    \centering
    \includegraphics[width=7in]{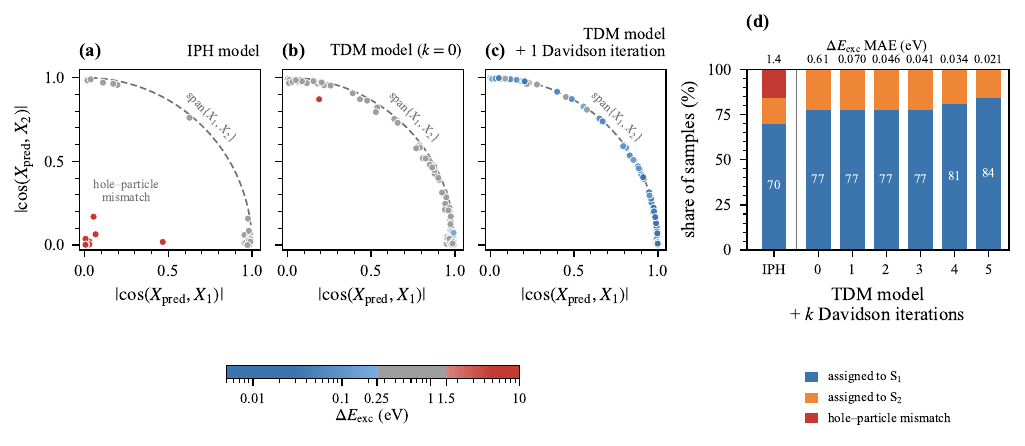}
    \caption{State selection for Gly$_2$. (a--c) Cosines of each prediction with the reference amplitudes of S$_1$ and S$_2$, for (a) the IPH model (50 test structures, one run), (b) the TDM model at $k = 0$, and (c) after one Davidson iteration (150 samples each). The color gives $\Delta E_{\mathrm{exc}}$, with all errors from 0.25 to 1.5~eV shown in gray. (d) Shares of the state assignments of Sec.~\ref{sec:evaluation}, with the MAE of each column on top.}
    \label{fig:cis-states}
\end{figure*}

To quantify the effect of the refinement, Fig.~\ref{fig:cis-ritz} shows the MAE as a function of the number of Davidson iterations $k$, started either from the TDM prediction or from the HOMO$\to$LUMO guess. A single iteration lowers the error of the prediction by a factor of 9 to 27 for every molecule. As explained by Eq.~\eqref{eq:rqerror}, even small components of the prediction along high-lying excitations raise the Rayleigh quotient appreciably, and a single iteration removes most of them [see also Fig.~\ref{fig:cis-states}(b,c) below]. Started from the HOMO$\to$LUMO guess, the same solver needs four (\ce{H2O}), five (\ce{H2O2}, \ce{CH3OH}, and \ce{CH3NH2}), or more than five iterations to reach the accuracy that the prediction attains after one. The prediction thus saves several iterations of an iterative excited-state solver, analogous to the SCF savings in Sec.~\ref{sec:res-hf-qm9}. For Gly$_2$ and Gly$_3$, however, further iterations from the prediction improve the error only slowly, e.g., from 0.07~eV at $k = 1$ to 0.02~eV at $k = 5$ for Gly$_2$. The origin of this slow convergence is a chemically interesting state-selection problem, which we analyze next.

\begin{figure}[tbp]
    \centering
    \includegraphics[width=3.5in]{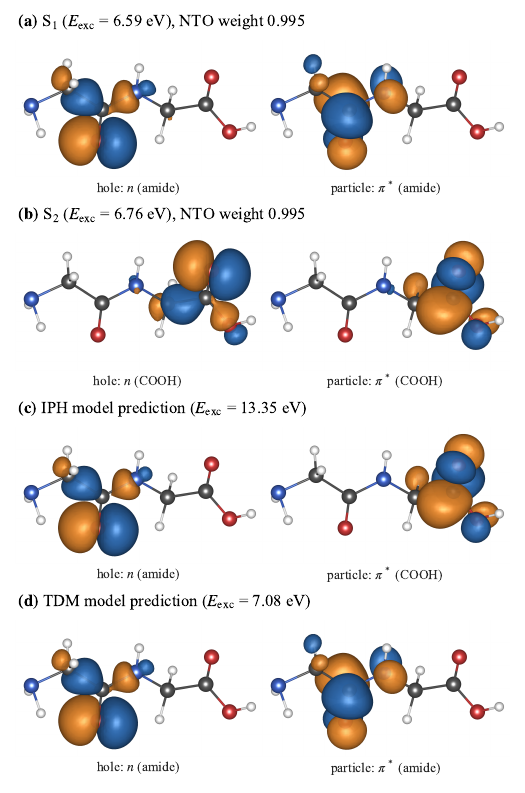}
    \caption{Leading hole (left) and particle (right) NTOs for a test configuration of Gly$_2$ (isosurface values $\pm 0.05$~a.u.). (a) S$_1$ and (b) S$_2$ from the reference CIS calculation, which are $n \to \pi^*$ excitations on the amide and carboxyl groups, respectively, separated by 0.17~eV. (c) Prediction of the IPH model, which pairs the hole of S$_1$ with the particle of S$_2$. (d) Prediction of the TDM model ($k = 0$), whose hole and particle both belong to S$_1$. $E_{\mathrm{exc}}$ is the excitation energy of each state or prediction; one Davidson iteration lowers that of the TDM model from 7.08 to 6.61~eV.}
    \label{fig:cis-nto}
\end{figure}

To understand what limits the accuracy for the two largest molecules, we examine Gly$_2$ in detail. Its two lowest singlet excitations are local $n \to \pi^*$ excitations on its two carbonyl groups, one in the amide (peptide) group and one in the carboxyl group [Fig.~\ref{fig:cis-nto}(a,b)].
Because the two chromophores are spatially separated, their electronic coupling is weak, and each excitation energy depends mainly on the local geometry of its own group.
Thermal fluctuations therefore shift the two excitation energies against each other: S$_1$ is localized on the amide group in 33 of the 50 test configurations and on the carboxyl group in the other 17, and the S$_1$--S$_2$ gap is below 0.1~eV in 28\% of them.
Because the weak coupling makes the avoided crossing between the two local excitations very narrow, the character of S$_1$ switches almost abruptly from one group to the other, and the S$_1$ amplitude is a nearly discontinuous function of the nuclear coordinates, which is an intrinsically difficult target for a model that represents smooth functions of the geometry.

Figure~\ref{fig:cis-states} shows how the two models cope with this near-degeneracy by comparing each prediction with $X_1$ and $X_2$ through Eq.~\eqref{eq:cosx}; a prediction that lies entirely in the span of $X_1$ and $X_2$ falls on the unit circle.
In the IPH model, 16\% of the predictions combine the hole of one state with the particle of the other [Fig.~\ref{fig:cis-states}(a,d)].
As illustrated in Fig.~\ref{fig:cis-nto}(c), such a mismatched pair places the hole on one carbonyl group and the excited electron on the other, i.e.,~it is an intergroup charge-transfer configuration.
It is therefore nearly orthogonal to both S$_1$ and S$_2$, and the loss of electron--hole attraction raises its energy by about 5 to 7~eV above $\omega_1$.
The TDM model, which learns the hole and the particle together, produces no such mismatches [Fig.~\ref{fig:cis-nto}(d)], and nearly all of its predictions lie close to the unit circle [Fig.~\ref{fig:cis-states}(b)]. However, 23\% of them are closer to S$_2$ than to S$_1$: the TDM model describes both local excitations correctly but, in about a quarter of the configurations, places the lowest excitation on the wrong group.

One Davidson iteration moves every prediction closer to the unit circle but leaves the state assignment unchanged [Fig.~\ref{fig:cis-states}(c,d)], because the Davidson method removes high-lying components quickly but separates nearly degenerate states only slowly;\citep{parlett1998} even after five iterations, 16\% of the predictions remain on S$_2$.
Selecting the wrong state, however, costs little energy. A refined prediction close to $X_2$ has an energy close to $\omega_2$, so its error approximates the S$_1$--S$_2$ gap. After one iteration, the predictions assigned to S$_2$ have a median error of only 0.10~eV, compared with 0.02~eV for those assigned to S$_1$, which shows that the wrong-state predictions occur mostly where the two states are nearly degenerate, and the MAE over all predictions is 0.07~eV.
The model thus fails gracefully: its residual error reflects a genuine physical ambiguity, namely which of two nearly degenerate local excitations is the lowest, rather than a deficiency in describing either of them. Gly$_3$, which contains an additional amide group and hence three low-lying $n \to \pi^*$ excitations, behaves similarly.

These observations suggest that, for molecules with several chromophore groups, the lowest adiabatic state is a poorly conditioned learning target, even though each local excitation varies smoothly with the geometry. Natural remedies are to learn several low-lying states together, e.g., the transition density matrices of S$_1$ and S$_2$ followed by a two-root Davidson refinement, or to learn locally defined, diabatic excitations.\citep{srsen2024diabatization, shakiba2024nonadiabatic} Because the TDM predictions already lie almost entirely in the span of the two lowest states, we expect such a multistate extension to remove most of the remaining error.
\section{Conclusions}
\label{sec:conclusions}

We have adapted the equivariant DeepH-E3 network, originally developed for the one-particle Hamiltonian, to learn three one-particle matrices in the AO basis: the HF density matrix, the virtual--virtual block of the MP2 density matrix, and the symmetrized transition density matrix of the lowest singlet excitation in CIS. For the HF density matrix, placing McWeeny purification in the forward pass lets the model concentrate on the occupied subspace. A single model trained on QM9 molecules predicts the HF energy of unseen molecules with an MAE of 0.47~$\kcalmolatom$, extends to larger molecules without a jump in error, and reaches 0.017~$\kcalmolatom$ after one SCF cycle, similar in magnitude to the error reported by Febrer \emph{et al.} after one SCF step from Kohn--Sham density matrices predicted with Graph2Mat,\citep{febrer2025graph2mat} although the methods, basis sets, and training-set sizes differ. As an initial guess, the predicted density matrix saves two to three SCF cycles. In two exploratory applications, the predicted $\Pvv$ of aspirin selects frozen natural orbitals whose FNO-CCSD correlation energies differ from those obtained with the exact $\Pvv$ by only 0.03 to 0.04~$\mathrm{kcal}\cdot\mathrm{mol}^{-1}$ per heavy atom, and the predicted transition density matrix, refined by a single Davidson iteration, gives S$_1$ excitation energies with an MAE of 0.1~eV or below for seven molecules. In all three cases, an inexpensive, physically motivated step, namely purification, the FNO readout, or a Davidson iteration, turns an approximate prediction into accurate observables.

Across the three targets, the accuracy depends only weakly on the size of the model, which suggests that the expressiveness of the model is not the main limitation. A more fundamental limitation lies in the geometric nature of the model, which represents the target matrix as a smooth function of the nuclear positions alone. This assumption holds for the HF density matrix of closed-shell organic molecules, whose large HOMO--LUMO gaps make the projector onto the occupied space vary smoothly with the geometry, but it breaks down when the electronic states of interest are nearly degenerate. The local excitations of the glycine oligomers are one example, in which the character of the lowest excited state switches abruptly across the configuration space and the model occasionally predicts the wrong state. Similar near-degeneracies are common in electronic ground states as well, e.g.,~in transition-metal complexes and materials with low-lying spin states or small gaps, where the electronic structure can change character with small changes of the geometry. Addressing this challenge, e.g., by learning quantities that remain smooth across near-degeneracies, such as the projector onto a group of nearly degenerate states or diabatic states, or by supplementing the geometric input with electronic information, as in models that take matrices or orbitals from inexpensive mean-field or semiempirical calculations as input,\citep{welborn2018mob, qiao2022orbnetequi, chen2021deepks, venturella2025unified, liu2025excitedwf} will be essential before such models can be applied to more complex electronic-structure methods and systems.
\section*{Conflict of interest}
The authors have no conflicts to disclose.

\section*{Acknowledgments}

This work was supported by the startup funds from the University of Maryland, College Park.
We also acknowledge computing resources provided by the Division of Information Technology at the University of Maryland, College Park.

\section*{Data availability}

The data that support the findings of this study are available via Zenodo: \href{https://doi.org/10.5281/zenodo.25130394}{https://doi.org/10.5281/zenodo.25130394}

\bibliography{refs}

\end{document}